\documentclass{aa} 
\usepackage{graphicx}
\usepackage{xcolor}

\usepackage{txfonts}
\usepackage{lipsum}
\usepackage{subcaption}
\usepackage{lscape}
\usepackage{placeins}
\usepackage{comment}
\usepackage[colorlinks=true, urlcolor=blue, linkcolor=blue, citecolor=blue]{hyperref}

\newcommand{\ico}{${\rm CO}\ J{=}2{-}1\ $}

\newcommand{\kms}{\rm km\ s^{-1}}

\begin{document}

   \title{ Spatially Resolved Gas Surface Densities in the HD 169142 disc from Pressure-broadened CO Line Wings }

\author{
    T. C. Yoshida\inst{1,2}
        \fnmsep\thanks{Corresponding author: tomohiroyoshida.astro@gmail.com}
     \and H. Nomura\inst{2}
    \and S. M. Andrews\inst{3}
    \and J. Bae\inst{4}
    \and M. Barraza-Alfaro\inst{5, 19}
    \and M. Benisty\inst{6}
    \and A. S. Booth\inst{3}
    \and G. Cataldi\inst{2}
    \and P. Curone\inst{7}
    \and I. Czekala\inst{8}
    \and S. Facchini\inst{1}
    \and D. Fasano\inst{9,6}
    \and K. Furuya\inst{10}
    \and C. Hall\inst{11,12,13}
    \and I. Hammond\inst{6}
    \and A. F. Izquierdo\inst{4,14}
        \fnmsep\thanks{NASA Hubble Fellowship Program Sagan Fellow}
    \and G. Lodato\inst{1}
    \and C. Longarini\inst{15}
    \and M. Momose\inst{2}
    \and G. Rosotti\inst{1}
    \and J. Stadler\inst{16,9}
    \and R. Teague\inst{5}
    \and T. Tsukagoshi\inst{17}
    \and D. J. Wilner\inst{3}
    \and A. J. Winter\inst{18}
}

\institute{
    Dipartimento di Fisica, Universit\`a degli Studi di Milano, Via Celoria 16, 20133 Milano, Italy
    \and National Astronomical Observatory of Japan, 2-21-1 Osawa, Mitaka, Tokyo 181-8588, Japan
    \and Center for Astrophysics $|$ Harvard \& Smithsonian, 60 Garden Street, Cambridge, MA 02138, USA
    \and Department of Astronomy, University of Florida, Gainesville, FL 32611, USA
    \and Department of Earth, Atmospheric, and Planetary Sciences, Massachusetts Institute of Technology, Cambridge, MA 02139, USA
    \and Max-Planck-Institut f\"ur Astronomie, K\"onigstuhl 17, 69117 Heidelberg, Germany
    \and Departamento de Astronom\'ia, Universidad de Chile, Camino El Observatorio 1515, Las Condes, Santiago, Chile
    \and School of Physics and Astronomy, University of St Andrews, North Haugh, St Andrews KY16 9SS, UK
    \and Universit\'e C\^ote d'Azur, Observatoire de la C\^ote d'Azur, CNRS, Laboratoire Lagrange, 06304 Nice, France
    \and RIKEN Pioneering Research Institute, 2-1 Hirosawa, Wako, Saitama 351-0198, Japan
    \and Department of Physics and Astronomy, University of Georgia, Athens, GA 30602, USA
    \and Center for Simulational Physics, University of Georgia, Athens, GA 30602, USA
    \and Institute for Artificial Intelligence, University of Georgia, Athens, GA 30602, USA
    \and Leiden Observatory, Leiden University, P.O. Box 9513, 2300 RA Leiden, The Netherlands
    \and Institute of Astronomy, University of Cambridge, Madingley Road, Cambridge CB3 0HA, UK
    \and European Southern Observatory, Karl-Schwarzschild-Str. 2, 85748 Garching bei M\"unchen, Germany
    \and Faculty of Engineering, Ashikaga University, 268-1 Omae-cho, Ashikaga, Tochigi 326-8558, Japan
    \and Astronomy Unit, School of Physical and Chemical Sciences, Queen Mary University of London, Mile End Road, London E1 4NS, UK
    \and Niels Bohr International Academy, Niels Bohr Institute, Blegdamsvej 17, DK-2100 Copenhagen Ø, Denmark
}

   \date{}

\abstract
   {Characterizing the physical and chemical structures of protoplanetary discs is fundamental to understanding the processes of planet formation. In particular, the gas surface density is a critical parameter, as it determines the quantitative potential for planet formation and the gas regulates physical and chemical processes within the disc. However, it has been challenging to observationally measure the gas surface densities with conventional methods.
   }
   {We aim to constrain the radial profile of the gas surface density in the nearby protoplanetary disc surrounding the 10 Myr-old Herbig Ae star HD 169142 and discuss its planet formation potential in terms of its gas content.} 
   {We produced a deep image cube of the \ico line at $0\farcs15$ resolution by concatenating all available archival Atacama Large Millimeter/submillimeter Array (ALMA) data. Our analysis focuses on the Lorentzian line wings resulting from pressure broadening, which is sensitive to the volume density of molecular hydrogen.}
   {We detect radially resolved pressure-broadened line wings and constrain the radial profile of the total gas surface density. The gas surface density shows a ring-like structure and peaks at $r=64$ au with a value of $13-51\ {\rm g\ cm^{-2}}$. The gas ring is colocated with the outer ring of the dust continuum disc. The gas mass within the ring at $r{\sim}64$ au is substantial and is estimated to be $22-90\ {M_{\rm Jup}}$. The gas surface density is around the threshold for gravitational instability. We also detect tightly wound spirals in the CO disc, implying that the disc is in a gravitationally self-regulated state.}
   {The detection of a significant reservoir of gas in a 10 Myr-old disc is not fully consistent with standard disc evolution scenarios, in which the gas disc is typically assumed to dissipate within the first few Myr. This may also extend the planet formation window beyond previous expectations.}


\titlerunning{Gas surface densities in HD 169142}
\authorrunning{Yoshida, T. C., et al.}

\maketitle
\nolinenumbers

\section{Introduction}
Characterizing the physical and chemical structures of protoplanetary discs provides the foundation for understanding planet formation processes.
In particular, the spatial distribution of the gas surface density is a fundamental quantity, as gas is the primary ingredient of giant planets.
Furthermore, the gas dynamics control the kinematics of dust grains, and the subsequent orbital evolution of planets can be significantly influenced by gas dissipation \citep[e.g.,][]{2010apf..book.....A}.
It is therefore crucial to observationally constrain how gas surface densities of a disc are distributed and evolve.

However, it has been challenging to observationally derive the gas surface densities.
This is primarily due to the lack of a direct tracer for the dominant component, molecular hydrogen.
Several indirect methods have therefore been employed to estimate gas surface densities and total disc masses. Dust continuum and optically thin CO isotopologue emission are widely used, but their conversion to gas surface densities relies on assumed gas-to-dust mass ratios and CO abundances, respectively, both of which can vary substantially through dust evolution and chemical processes \citep[e.g.,][]{2016ApJ...828...46A, 2017A&A...599A.113M, 2020ApJ...899..134K}.
Far-infrared HD emission lines would be a more reliable tracer, although the inferred gas mass is sensitive to the temperature structure and dust extinction, and currently there is no instrument that can observe these lines \citep{2013Natur.493..644B,2017A&A...605A..69T}.
Disc rotation curves offer a constraint through the contribution of disc self-gravity \citep[e.g.,][]{2021ApJ...914L..27V, 2023MNRAS.518.4481L, 2024ApJ...970..153A, 2024A&A...686A...9M}, although this approach is primarily sensitive to the total gas mass rather than the radial surface density profile.
Combining CO isotopologue and $\mathrm{N_2H^+}$ emission can constrain the CO abundance and gas mass simultaneously \citep{2022ApJ...926L...2T,2025ApJ...984L..18T,2025ApJ...989....5T}; however, the inferred masses remain sensitive to assumptions in the chemical network, and determining the surface density profiles with this method would still be challenging.

Recently, a novel approach to constrain the surface density profiles utilizing the pressure-broadened line wings of the CO lines has been proposed and demonstrated \citep{2022ApJ...937L..14Y, 2025ApJ...984L..19Y, 2025ApJ...980...50Y}. Pressure broadening of a spectral line arises from collisions with other molecules and results in a Lorentzian line profile \citep{lorentz1916theory}. In typical disc environments, where molecular hydrogen is the dominant gaseous species, the Lorentzian width is a function of its number density, rendering it uniquely sensitive to the gas volume and surface densities.

In this paper, we focus on the protoplanetary disc surrounding HD 169142, a Herbig Ae star located at a distance of $115$ pc \citep{2023A&A...674A...1G} \footnote{In the analysis, an earlier estimate of $117$ pc \citep{2006A&A...456.1045B} is adopted, however, the difference is small and does not affect the results.} and hosting a well-studied protoplanetary disc.
This system was identified as an object isolated from all known star-forming regions and stellar associations \citep[e.g.,][]{2006AJ....131.2290R}; however, it has recently been identified as a candidate member of the Scorpius-Centaurus (Sco-Cen) association \citep{2023ApJ...954..134K}, although it was not included in some other catalogues \citep[e.g., ][]{2023A&A...678A..71R}.
Still, it is notable that it is isolated from major molecular clouds.
The stellar mass is measured to be ${\sim}1.5\ M_{\odot}$ from rotation curve fitting of the CO disc \citep[e.g.,][]{2006AJ....131.2290R, 2022MNRAS.517.5942G}.
The system age is estimated to be ${\sim}10$ Myr, and the mass accretion rate is approximately $(1.5{-}2.7) \times 10^{-9}\ M_\odot\ {\rm yr^{-1}}$ \citep{2007ApJ...665.1391G, 2017ApJ...850...52P, 2015ApJ...798...94W}.

The dust component of the disc has been extensively characterized across various wavelengths ranging from radio to optical \citep{2010PASJ...62..347F, 2012ApJ...752..143H, 2013ApJ...766L...2Q, 2014ApJ...791L..36O, 2015PASJ...67...83M, 2017A&A...600A..72F, 2019ApJ...881..159M, 2019AJ....158...15P, 2025AJ....170..278L, 2026ApJ..1007..198Y},
consistently revealing a structure consisting of two major rings at approximately 25 au and 60 au from the central star (Figure \ref{fig:images}).
High-resolution observations have further demonstrated that the outer ring comprises at least three narrow (${\sim}$5 au) rings \citep{2019AJ....158...15P}.
In \citet{2026ApJ..1007..198Y}, a visibility-based analysis of the spectral energy distribution from ALMA Bands 3 to 9 (3--0.5 mm) is presented, providing estimates for radial profiles of dust properties, including dust surface densities and maximum grain sizes.

CO emission lines have revealed gas gaps that correspond to the observed dust gaps \citep{2017A&A...600A..72F, 2022A&A...663A..23L}.
\citet{2021ApJ...920L..33Y} and \citet{2022MNRAS.517.5942G} investigated the kinematic structures and found evidence of meridional flows or local deviations from Keplerian rotation.
\citet{2022MNRAS.517.5942G} derived a gas surface density profile based on the ${\rm C^{18}O}\ J{=}2{-}1$ line intensity under the assumption of optically thin emission.
However, the peak brightness temperature exceeds 50 K even at 60 au \citep{2022MNRAS.517.5942G}, suggesting that the line may be significantly optically thick, tracing the elevated layer with a temperature higher than that of the midplane, ${\sim}30$ K \citep{2023A&A...678A.146B}.

This disc is among the few with detections of infrared point sources interpreted as protoplanets.
A compelling case is presented by \citet{2023MNRAS.522L..51H}, where a point source at 37 au (in between the first and second major dust rings) was identified across three independent epochs.
The measured proper motion of this source is consistent with Keplerian rotation, supporting its interpretation as a protoplanet, HD 169142 b.
This is further supported by detections of shock tracers such as SiS and SO around the planet \citep{2023ApJ...952L..19L}.

These characteristics of the HD 169142 disc, including the presence of protoplanet candidates, rings, and gaps, make this system an ideal laboratory for studying planet formation. Moreover, its nearly face-on orientation is advantageous for pressure-broadening studies, as it minimizes contamination from Keplerian shear.
In this work, we present new measurements of the gas surface density in the HD 169142 disc.
By combining multiple archival projects, we produced a high-sensitivity image cube of the \ico line, which enabled the detection of spatially resolved pressure-broadened line wings.
We retrieved the gas surface density profile and discuss the resulting physical implications.
Section \ref{sec:obs} details the observations, and Section \ref{sec:gas} provides the analysis.
The results on the gas disc properties are discussed in Section \ref{sec:gas_res}, suggesting a substantial gas reservoir.
In Section \ref{sec:GI}, we present evidence of a tightly wound spiral structure in the gas disc that can be induced by gravitational instability of the disc, which is possible given the inferred high disc mass.
Finally, we discuss the results in Section \ref{sec:disc} and summarize our conclusions in Section \ref{sec:conc}.

\section{Observations and Data Reduction}\label{sec:obs}

\begin{figure}[hbtp]
\centering
    \includegraphics[width=0.9\columnwidth]{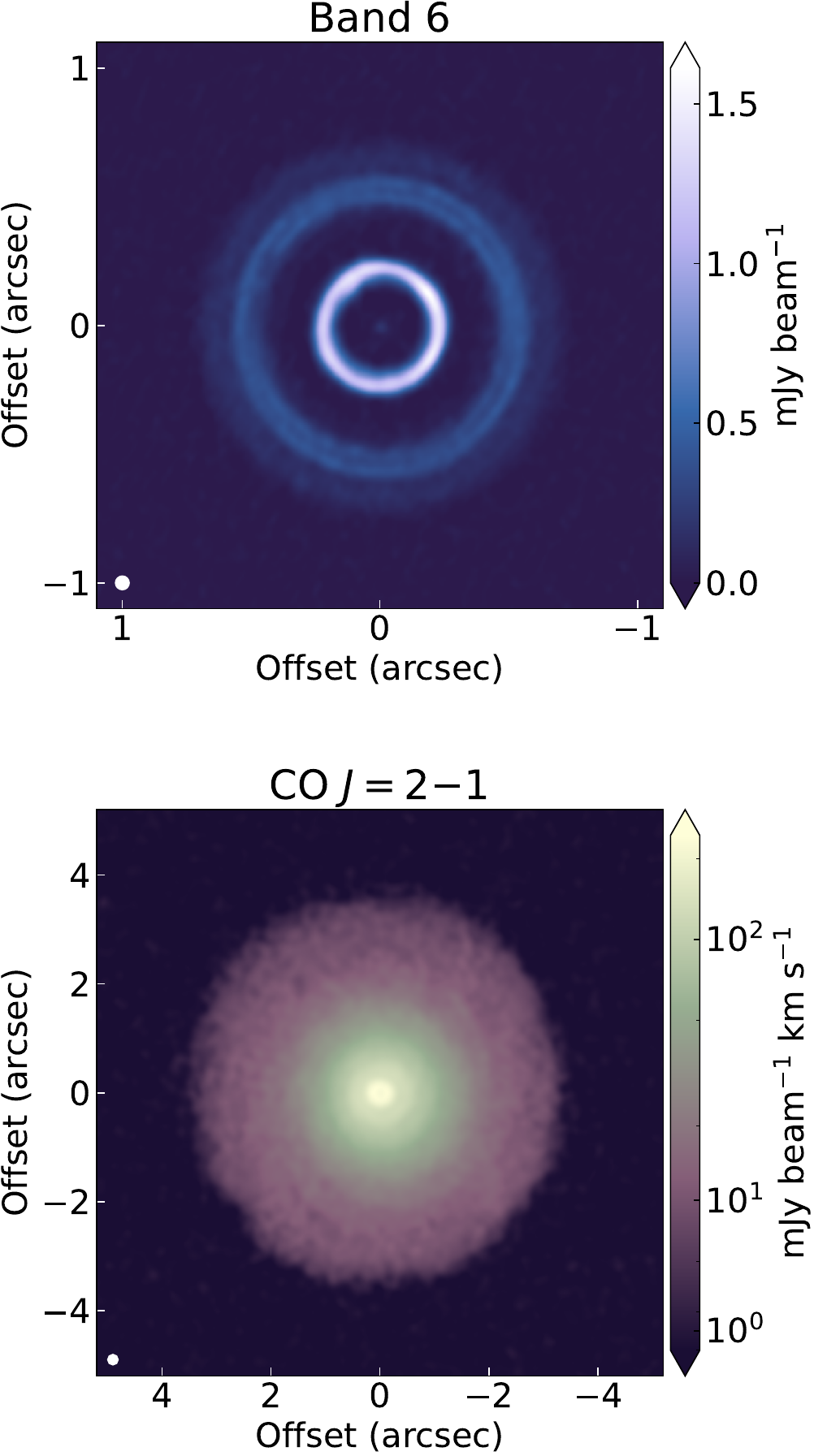}
    \caption{Band 6 continuum and $^{12}$CO integrated intensity images. The circles at the bottom left indicate the synthesized beam sizes. Note the difference in the spatial scales between the two panels.}
    \label{fig:images}
\end{figure}

We retrieved archival data from the ALMA Science Archive for projects that included the \ico line at 230.538 GHz (Band 6) within their spectral setups. Four specific projects were identified (Project IDs: \#2013.1.00592.S, 2015.1.00490.S, 2015.1.01301.S, and 2016.1.00344.S). As these datasets were also analyzed by \citet{2026ApJ..1007..198Y}, we refer the reader to that work for further details regarding the observations and calibration procedures. In summary, we performed pipeline processing and self-calibration using the continuum data, subsequently applying the calibration solutions to the CO data via the exoALMA pipeline \citep{2025ApJ...984L...6T, 2025ApJ...984L...7L}. The continuum emission was subtracted from the line data in the visibility plane.

While ALMA observations typically yield a synthesized beam that is well approximated by a two-dimensional Gaussian, the combination of data from four different programs in this study resulted in a significantly non-Gaussian beam. This effect is particularly pronounced when employing a relatively large robust parameter to weight shorter baselines more heavily.
Such weighting is a necessary step to enhance the surface brightness sensitivity of the \ico images. This non-Gaussianity in the point spread function (PSF) can introduce artificial structures or lead to inaccurate intensity estimates, a phenomenon known as the Jorsater--van Moorsel (JvM) effect \citep{1995AJ....110.2037J, 2021ApJS..257....2C}. Minimizing these artifacts is important for a robust analysis of line-wing emission. Consequently, we developed a novel weighting scheme that can suppress these artifacts, detailed in Appendix \ref{app:weighting}, and applied it to the \ico data. Our fiducial image possesses a circular beam of $0\farcs15$ and a channel width of $0.2\ {\rm km\ s^{-1}}$, with an estimated RMS noise level of $1.6\ {\rm mJy\ beam^{-1}}$.
Note that the native channel widths of the four datasets span $\sim0.08-0.16\ \kms$.

Figure \ref{fig:images} displays the resulting images for the Band 6 ($\lambda = 1.3$ mm) continuum and the integrated \ico intensity. Multiple rings are clearly resolved in the continuum emission. In contrast, the \ico moment-zero map appears less structured, although potential non-axisymmetric features are discussed in detail in Section \ref{sec:GI}. Those morphologies are consistent with previous observations \citep[e.g.,][]{2019ApJ...881..159M, 2019AJ....158...15P, 2021ApJ...920L..33Y}.

\section{Analysis} \label{sec:gas}

\subsection{Azimuthally stacked spectrum} \label{sec:stacked}
\begin{figure*}[hbtp]
\centering
    \includegraphics[width=1.0\textwidth]{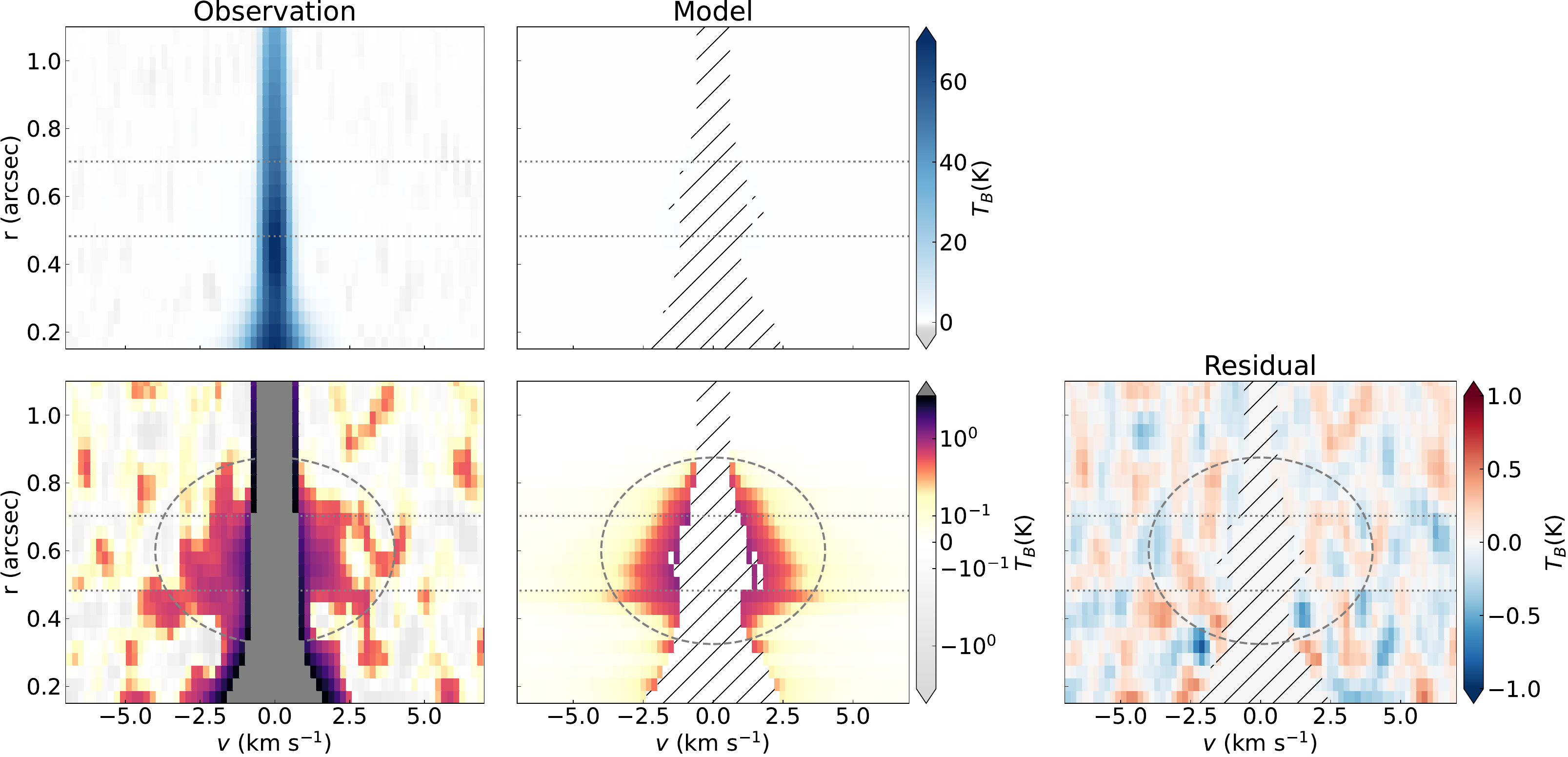}
    \caption{(Left) Stacked spectra of the observed \ico lines. The upper and lower panels show the same data with different color scales; the lower panel is spectrally smoothed over three channels ($0.6\ \kms$) to highlight faint emission. The dashed line indicates the radial range of the outer dust ring, while the dotted circle highlights the detected line wings. (Middle) Stacked spectra of the best-fit model presented in the same format as the observations. Hatched regions mark the line cores and are excluded from the fitting process (see the text). (Right) Residuals between the observations and the best-fit model.}
    \label{fig:teardrop}
\end{figure*}

\begin{figure}[hbtp]
\centering
    \includegraphics[width=1.0\columnwidth]{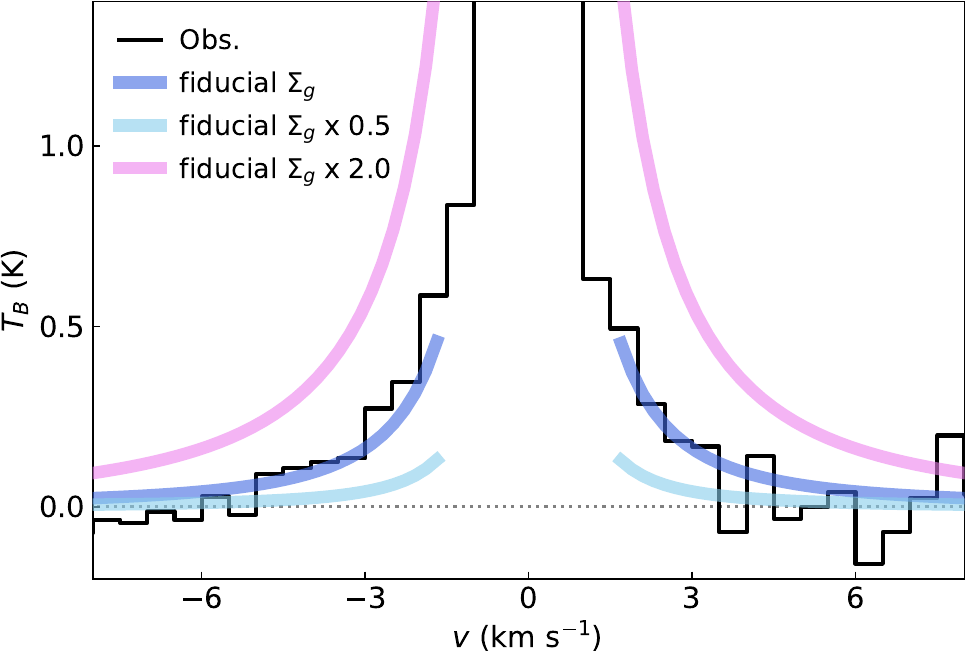}
    \caption{Radial average of the stacked spectra for the region $r=0\farcs4$--$0\farcs7$. Colored lines represent model spectra generated with scaled gas surface densities, where the ``fiducial'' case corresponds to the best-fit model. Note that the coarsest velocity resolution among the datasets is $0.16\ \kms$, and the channel width is $0.2\ \kms$.}
    \label{fig:slice}
\end{figure}

We search for faint wing features attributable to pressure broadening within the \ico image cube. Following the methodology of \citet{2025ApJ...984L..19Y}, we azimuthally stacked the spectra under the assumption that the CO gas follows Keplerian rotation \citep{2016ApJ...832..204Y, 2016A&A...592A..49T}. For the practical implementation, we utilized the Python module $\tt gofish$ \citep{2019JOSS....4.1632T}.
We adopted an inclination of $13^\circ$, a position angle of $5.32^\circ$, a stellar mass of $1.47\ {\rm M_\odot}$, and a systemic velocity of $6.895\ \kms$ \citep{2022MNRAS.517.5942G}.
The resulting stacked spectra are shown in Fig. \ref{fig:teardrop}, and the radial average between $r=0\farcs4$ and $0\farcs7$ is presented in Fig. \ref{fig:slice}.

The spectra exhibit broad (${\sim}3\ \kms$) line wings at approximately $0\farcs6$ from the central star, coinciding with the location of the outer dust ring.
This feature resembles the pressure-broadened line wings detected in the RX J1604.3-2130 A (hereafter J1604) disc \citep{2025ApJ...984L..19Y}. Such broad and symmetric line wings cannot be explained by high-temperature components or subsonic turbulence, as previously discussed for the TW Hya and J1604 discs \citep{2022ApJ...937L..14Y, 2025ApJ...984L..19Y}.

The deviation of the line center velocity from Keplerian rotation is on the order of $0.05\ \kms$ \citep{2022MNRAS.517.5942G}, meaning that the wings are unlikely to be due to, for example, vertical motion of the bulk CO gas.
However, this does not necessarily exclude the possibility of broad line components in addition to the gas in Keplerian rotation, such as disc winds.
In the prior studies, this possibility was excluded because an optically thick dust continuum might obscure the redshifted component, leading to asymmetric line profiles, even if such winds were present.  In the HD 169142 disc, however, the dust rings are narrow, and the effective optical depth after beam convolution in Band 6 is relatively low, even at its peak \citep{2026ApJ..1007..198Y}.
This low opacity allows emission from the far side of the disc to be observed, meaning that vertical flows cannot be entirely ruled out based on symmetry alone. Nevertheless, if the observed wings were driven by disc winds, their colocation with the dust ring would be puzzling, as such winds are typically expected to originate from more highly ionized regions or radially extended regions. For instance, \citet{2023ApJ...950..147G} identified a disc wind in the AS 209 disc that is colocated with a gap rather than a ring, and \citet{2026ApJ..1000L..14B} detected disc winds over a $>100$ au range in the outer region of the MWC 758 disc.
Furthermore, we have confirmed through synthetic observations (Appendix \ref{app:sim}) that these line wings are not artifacts of the spectral response or the imaging process. Consequently, we attribute these features to pressure-broadened line wings and use them to constrain the gas surface density profile.

\subsection{Spectral Line Modeling}
Previous analyses of pressure-broadened line wings have been conducted for the TW Hya and J1604 discs \citep{2022ApJ...937L..14Y, 2025ApJ...984L..19Y}. 
For TW Hya, a visibility-based analysis was utilized because the wing emission was detected only in the central, marginally resolved region ($r\lesssim10$ au). 
In contrast, for J1604, a 1D radiative transfer model was fitted to spatially resolved stacked spectra, assuming specific vertical temperature and density structures. 
The advantage of the latter method is that the entire spectrum, encompassing both optically thin line wings and optically thick line cores, can be modeled simultaneously. 
However, \citet{2025ApJ...984L..19Y} demonstrated that the derived gas surface densities are largely independent of the assumed vertical temperature structure, because they are effectively derived from the optically thin line wings originating near the midplane.
Therefore, in this work, we focus specifically on the wing emission and employ simple zero-dimensional radiative transfer models, as detailed below.

We fit our models in each radial bin of the stacked spectra to derive the gas surface density profile. The intensity, $I(v)$, at each radius is assumed to originate from a homogeneous slab and is calculated as:
\begin{equation}\label{eq:slab}
    I(v) = B_\nu(T)( 1 - e^{-\tau(v)} ),
\end{equation}
where $B_\nu(T)$ is the Planck function at frequency $\nu$ and temperature $T$, and $\tau(v)$ is the optical depth profile of the CO line. 
A Voigt profile is adopted to account for both thermal and pressure broadening.
We assume local thermodynamic equilibrium.
We use Einstein coefficients, energy levels, and frequencies from the CDMS database \citep{1994ApJS...95..535G, 2005JMoSt.742..215M}, while pressure-broadening parameters are obtained from the HITRAN database \citep{2022JQSRT.27707949G, 2022ApJS..262...40T}. 
The optical depth $\tau(v)$ is a function of $T$, the gas surface density $\Sigma_g$, and the $\rm CO/{\rm H_2}$ abundance ratio $X_{\rm CO}$ \citep{2022ApJ...937L..14Y}. 
Our model consists of three free parameters at each radius.

At each radial location, we compared the model spectrum with the wings of the observed spectrum. 
Here, the line wings are defined as the channels where the brightness temperature is below 1 K to ensure that the emission is optically thin; the temperature around this region is higher than ${\sim}20$ K \citep{2026ApJ..1007..198Y}, which corresponds to ${\sim}15$ K in the Rayleigh–Jeans approximation, meaning that a brightness temperature of $<1$ K guarantees an optical depth of $<1/15$.
Channels with a brightness temperature exceeding 1 K are masked during the fitting process, as indicated by the hatched regions in Fig. \ref{fig:teardrop}. 
We employ Markov Chain Monte Carlo (MCMC) methods to sample the posterior distribution of the parameters.
For the temperature $T$, we adopt a broad Gaussian prior with a mean defined by:
\begin{equation}\label{chap5:eq:tmid}
    T_{\rm mean} = \left( \frac{\psi L_\star }{ 8 \pi \sigma_{\rm SB} r^2 } \right)^{0.25},
\end{equation}
and a standard deviation of 50\% of this value at each radius.
We assume a flaring angle of $\psi=0.035$, as values between 0.02 and 0.05 have been shown to adequately explain disc intensity profiles \citep{2018ApJ...869L..42H}. 
The stellar luminosity is set to $L_\star = 8.8\ L_{\odot}$, representing the median of various estimates \citep{2006ApJ...653..657M, 2012A&A...544A..78M, 2015ApJ...798...94W, 2015PASJ...67...83M} and scaled to the adopted distance. 
In these expressions, $\sigma_{\rm SB}$ denotes the Stefan-Boltzmann constant. 
Additionally, we use uniform priors for the remaining parameters: $\log_{10} (\Sigma_g\ {\rm g\ cm^{-2}}) \in [-1, 3]$ and $\log_{10} X_{\rm CO} \in [-7, -3]$. 
The MCMC analysis is performed using the $\tt emcee$ code \citep{2013PASP..125..306F}, with 2000 steps (including 1000 burn-in steps) and 32 walkers for radii ranging from $r=0\farcs2$ to $r=1\farcs1$.

\section{Results} \label{sec:gas_res}
\begin{figure}[hbtp]
    \includegraphics[width=1.0\columnwidth]{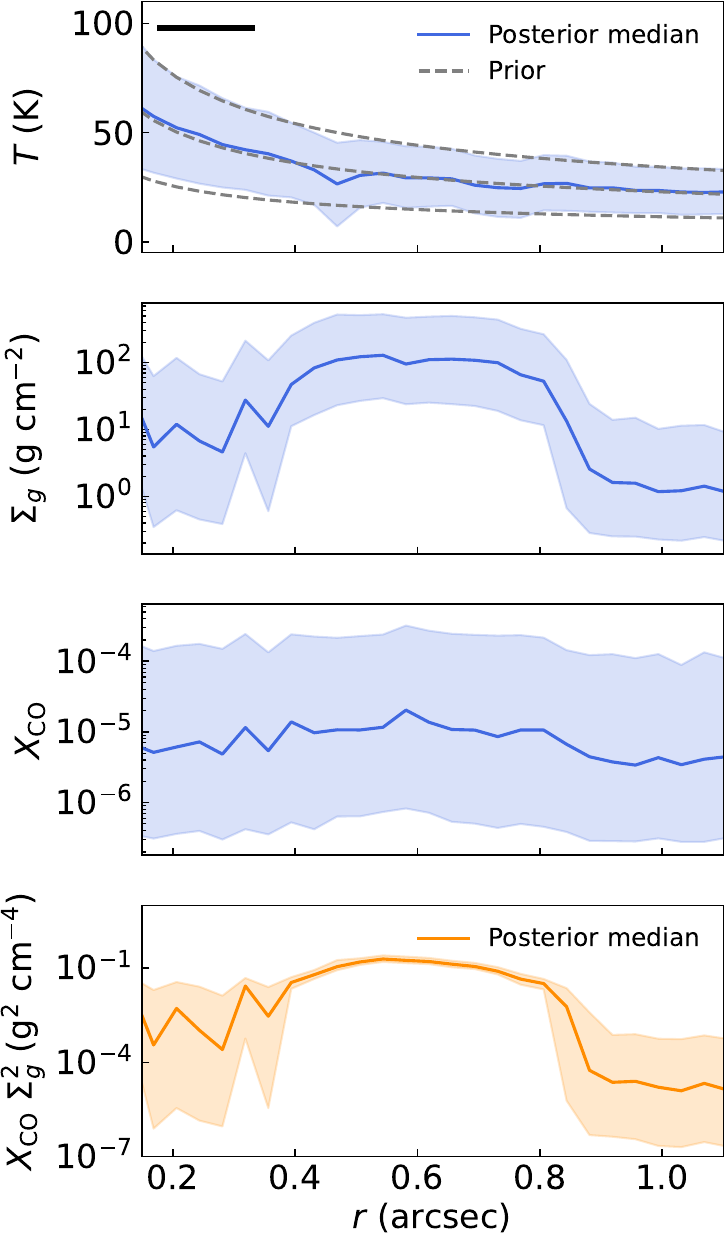}
    \caption{Posterior distributions of the gas temperature, surface density $\Sigma_g$, $X_{\rm CO}$, and the product $X_{\rm CO} \Sigma_g^2$ derived from the \ico spectral modeling. Note that $X_{\rm CO} \Sigma_g^2$ is calculated from the sampled $\Sigma_g$ and $X_{\rm CO}$ values. Colored regions indicate the 16th--84th percentile ranges. The black bar in the top panel represents the synthesized beam size. The dashed lines in the $T$ panel indicate the $\pm1\sigma$ range with the median of the prior (Eq. \ref{chap5:eq:tmid}). The upper and lower boundaries of the $\Sigma_g$ and $X_{\rm CO}$ panels correspond to their prior ranges, and the full ranges are also allowed by the posteriors.}
    \label{fig:gas_posterior}
\end{figure}

\subsection{Gas surface densities from \ico} \label{sec:stability}

The posterior distributions of the free parameters are shown in Fig. \ref{fig:gas_posterior}.
The temperature posterior spans the entire prior range and $X_{\rm CO}$ remains largely unconstrained.
The gas surface density is weakly constrained to be $10-1000\ {\rm g\ cm^{-2}}$ for the given temperature and $X_{\rm CO}$ prior ranges.
The bottom panel of Fig. \ref{fig:gas_posterior} displays the posterior distribution of the quantity $X_{\rm CO} \Sigma_g^2$, showing strong constraints at radii between $r=0\farcs4$ and $0\farcs8$, where the line wings are most clearly detected.
This is because pressure-broadened line wings are inherently sensitive to this product $X_{\rm CO} \Sigma_g^2$.
Note that the uncertainty range of this quantity reflects the prior range of the temperature and observational noise.
This tight constraint means that, even if $X_{\rm CO}$ is uncertain by a factor of ${\sim}10^3$, the uncertainty in $\Sigma_g$ can be reduced to a factor of $\sqrt{10^3}\sim32$, using only a $^{12}$CO line.
If an optically thin isotopologue is available, this uncertainty can be further reduced by assuming the isotopologue ratio.
The best-fit model spectra and the corresponding residuals are shown in Fig. \ref{fig:teardrop}.
Figure \ref{fig:slice} presents the radially averaged best-fit model alongside versions with scaled gas surface densities for a fixed $X_{\rm CO} = 10^{-4}$, illustrating the sensitivity of the line wings to the total gas mass.

\begin{figure*}[hbtp]
    \includegraphics[width=1.0\textwidth]{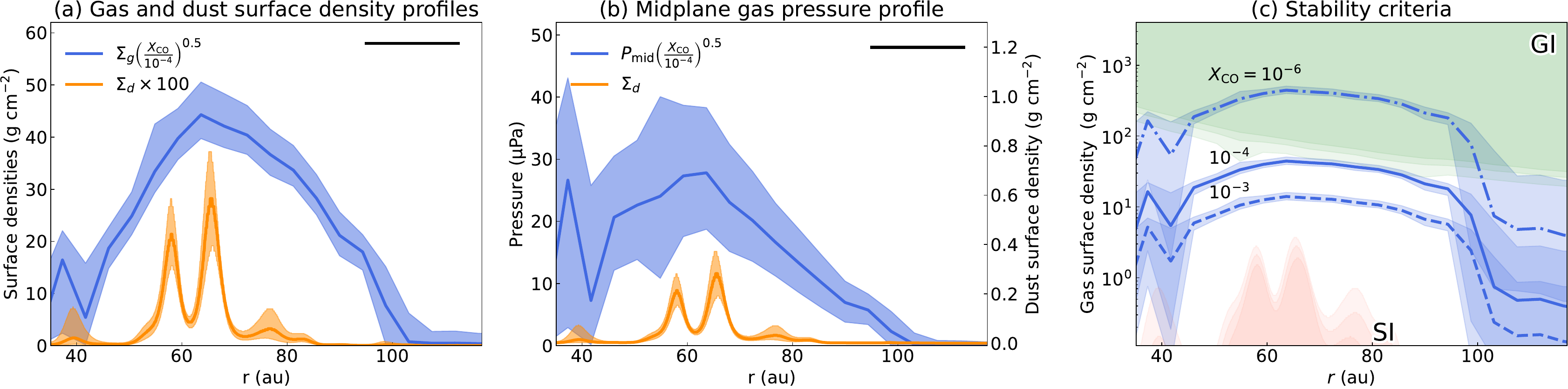}
    \caption{(a) Surface density profiles of the gas (this work) and dust \citep{2026ApJ..1007..198Y}. The gas surface density is plotted assuming a fiducial value of $X_{\rm CO}=10^{-4}$. The error margins primarily reflect the uncertainty propagated from the temperature prior. The black bar indicates the beam size of the CO data. (b) Midplane gas pressure profile compared with the dust surface density. { (c) Gas surface density profiles for various $X_{\rm CO}$ values, overlaid with the threshold for gravitational instability (GI) and a reference gas-to-dust surface density ratio of 10 (SI). These reference surface densities} are calculated from constrained quantities (temperature and dust surface density) and are plotted for the 16th, 50th, and 84th percentiles as shaded regions.}
    \label{fig:sigmas}
\end{figure*}

To analyze the radial profile of the gas surface density, we tentatively adopted an ISM-like value of $X_{\rm CO}=10^{-4}$, assumed to be constant across the disc, and plotted the resulting gas surface density profile in Fig. \ref{fig:sigmas}a. The gas surface density profile exhibits a local maximum coinciding with the outer dust ring at $r{\sim}65$ au.
Furthermore, the surface density decreases by a factor of $\gtrsim 3$ from this peak toward a gas-depleted gap at $r{\sim}40$ au.

In Fig. \ref{fig:sigmas}b, the midplane gas pressure profile is presented, calculated directly from the posterior distributions. The primary source of uncertainty is the temperature prior; the adopted factor-of-two range in temperature propagates directly to the pressure and dominates the error budget. Assuming the radial temperature dependence follows a power law consistent with the prior (i.e., $T \propto r^{-0.5}$), the results suggest a gas pressure maximum, or at least a significant local variation, at $r{\sim}60$ au.

{
While the \ico data alone cannot fully constrain $X_{\rm CO}$, dynamical stability criteria can be used to narrow the uncertainty. In Fig. \ref{fig:sigmas}c, we compare the gas surface density profiles for various $X_{\rm CO}$ values with stability thresholds for gravitational instability (GI).
We calculated the surface densities for which Toomre's $Q$ \citep{1964ApJ...139.1217T},
\begin{equation}
\frac{c_s \Omega_k}{\pi G \Sigma_g},
\end{equation}
equals unity, where $c_s$ is the sound speed based on the temperature posterior, $\Omega_k$ is the Keplerian frequency, and $G$ is the gravitational constant.
The nearly axisymmetric appearance of the disc (Fig. \ref{fig:images}, but see Section \ref{sec:GI}) suggests that Toomre's $Q$ should be $\mathcal{O}(1)$ or larger.
{ By combining this stability constraint with the upper limit on the CO abundance from theoretical and observational studies \citep[e.g.,][]{2020ApJ...899..134K}, $X_{\rm CO} < 10^{-3}$, we constrain the likely range of $X_{\rm CO}$ to $10^{-4}$--$10^{-3}$.}

While the GI criterion provides an upper limit on the gas surface density, a rough lower limit may be motivated by the expectation that the disc is not excessively dust-rich, as enhanced dust-to-gas ratios may promote efficient planetesimal formation via the streaming instability \citep[SI;][]{2005ApJ...620..459Y}.
As a reference, we also plot the gas surface density corresponding to a gas-to-dust surface density ratio of 10 in Fig. \ref{fig:sigmas}c.
Even for $X_{\rm CO}=10^{-3}$, the inferred gas surface density remains above this reference value.
}

\subsection{Further constraints from the ${\rm ^{13}C^{18}O}$ line}

\begin{figure}[hbtp]
    \includegraphics[width=1.0\columnwidth]{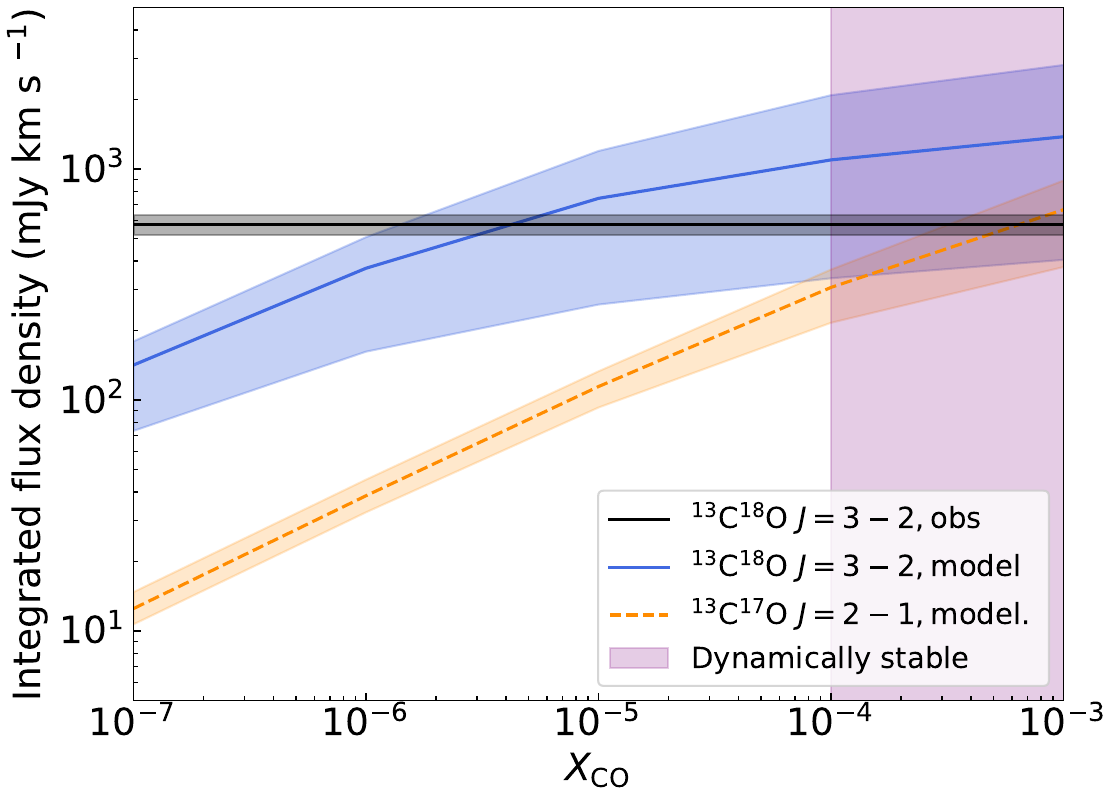}
    \caption{Predicted integrated flux densities for the ${\rm ^{13}C^{18}O}\ J=3-2$ and ${\rm ^{13}C^{17}O}\ J=2-1$ lines as a function of $X_{\rm CO}$, compared with the ${\rm ^{13}C^{18}O}\ J=3-2$ observations by \citet{2026AJ....171..128B}. Shaded areas represent the 16th--84th percentile predictions propagated from the spectral fitting. The $X_{\rm CO}$ range required by dynamical stability is also indicated. A value of $X_{\rm CO}=10^{-4}$--$10^{-3}$ is consistent with the observations.}
    \label{fig:co_isos}
\end{figure}

To independently determine $X_{\rm CO}$ and $\Sigma_g$ without invoking stability arguments, the CO column density ($\propto X_{\rm CO } \Sigma_g $) must be measured using optically thin CO isotopologues \citep{2022ApJ...937L..14Y}. Recently, \citet{2026AJ....171..128B} detected the ${\rm ^{13}C^{18}O}\ J=3-2$ line in this disc, measuring an integrated flux density of ${\simeq}570\ {\rm mJy\ km\ s^{-1}}$. 
To verify the consistency of our results, we calculated the predicted ${\rm ^{13}C^{18}O}\ J=3-2$ flux as a function of $X_{\rm CO}$ based on our fit to the \ico pressure-broadened line wings.
Assuming an isotopologue ratio of ${\rm ^{12}C^{16}O}/{\rm ^{13}C^{18}O}=38433$ \citep{1999RPPh...62..143W} and employing the posterior distribution of the \ico line fitting ($T$, $\Sigma_g$, and $X_{\rm CO }$), we simulated the intensity profile within $r=40-105$ au using Eq. \ref{eq:slab}. Spectroscopic parameters were taken from the CDMS database \citep{2005JMoSt.742..215M}, originally from \citet{2000ZNatA..55..441K} and \citet{2003JMoSp.217...19P}. We chose this radial range because the gas mass is dominated by the 60 au ring, as supported by the observed peak in the ${\rm ^{13}C^{18}O}$ emission around this radius \citep{2026AJ....171..128B}.

Figure \ref{fig:co_isos} shows that the predicted ${\rm ^{13}C^{18}O}$ integrated flux is consistent with $X_{\rm CO}{=}10^{-4}$--$10^{-3}$. Although the ${\rm ^{13}C^{18}O}$ line is optically thick in most regions, limiting its sensitivity to the total column density, it remains consistent with the stability-derived range ($X_{\rm CO} > 10^{-4}$ ). Future observations of the ${\rm ^{13}C^{17}O}\ J=2-1$ line (orange line in Fig. \ref{fig:co_isos}) would provide a more robust measurement, as it is expected to be optically thin. Note that we adopt an isotopologue ratio of ${\rm ^{13}C^{18}O}/{\rm ^{13}C^{17}O}=3.6$ \citep{1999RPPh...62..143W} for this prediction.

Based on the constraints from Section \ref{sec:stability} and available CO isotopologue data, we estimated the peak gas surface density to be $13-51\ {\rm g\ cm^{-2}}$, accounting for uncertainties in $X_{\rm CO}$, temperature, and noise.
Integrating the surface density from $r=50$ to $90$ au yields a gas mass in the ring of $0.02-0.09\ M_\odot$ ($22-90\ M_{\rm Jup}$).

\subsection{Spiral arms in \ico} \label{sec:GI}
The results described so far suggest that the disc, and particularly the ring structure, is remarkably massive. While direct constraints on the stability remain to be fully established, the requirement for consistency between observations and theoretical predictions suggests that Toomre's $Q$ is on the order of unity.
In such massive discs, a gravito-turbulent state is expected to emerge, depending on the cooling timescale \citep{2009MNRAS.393.1157C, 2016ARA&A..54..271K, 2021A&A...650A..49B}. This state can produce multiple, tightly wound spiral density waves, which are potentially detectable in molecular line observations \citep[e.g.,][]{2020ApJ...904..148H, 2025ApJ...984L..21B}. Theoretical models predict pitch angles for these spirals of approximately $10^\circ$ across the disc, with a dominant azimuthal wave mode of $m{\sim}5$ for a disc-to-stellar mass ratio of $0.1$ \citep{2009MNRAS.393.1157C, 2015ApJ...812L..32D}.

\begin{figure}[hbtp]
    \includegraphics[width=1.0\columnwidth]{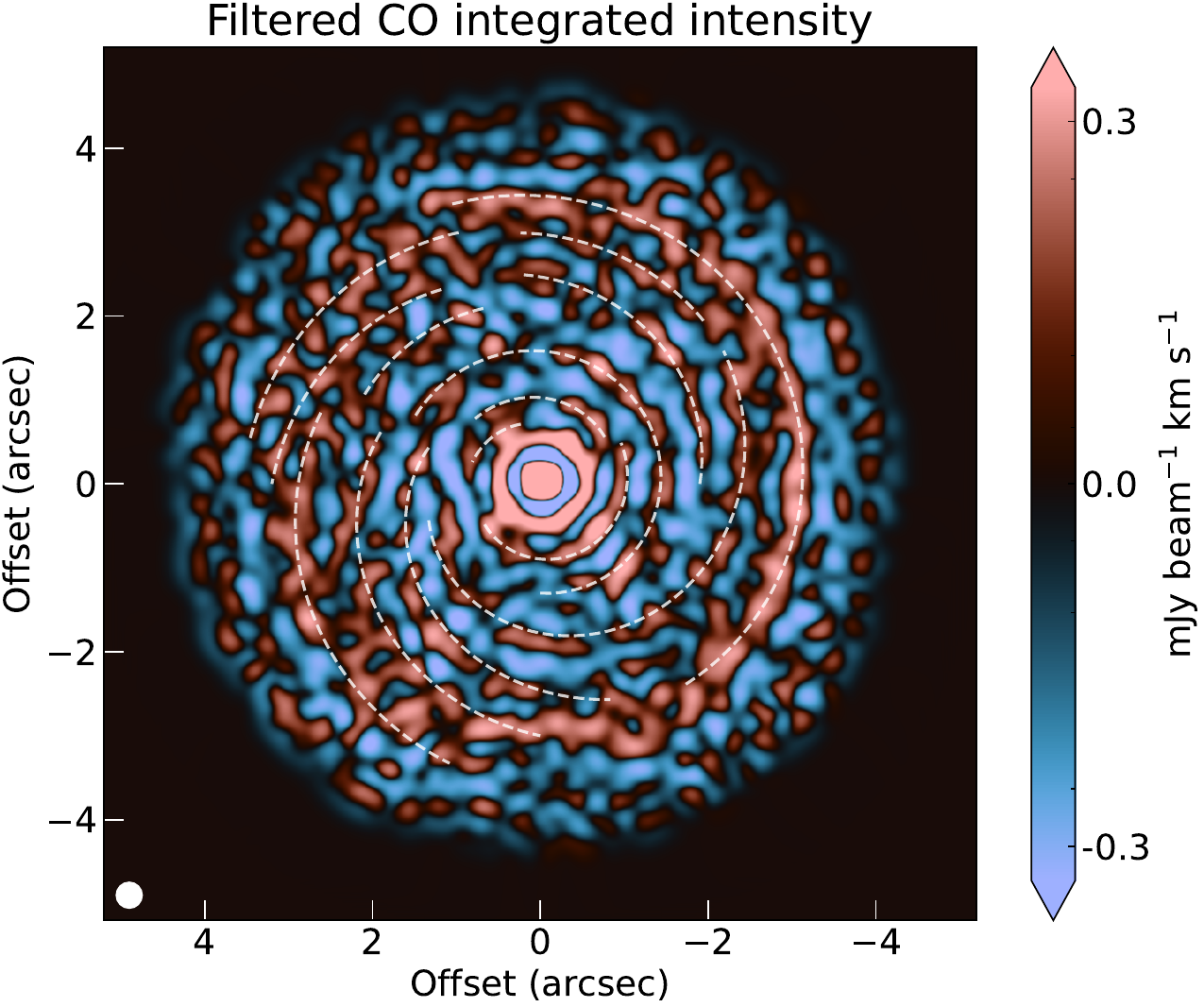}
    \caption{\ico integrated intensity map filtered using an expanding kernel \citep{2024Natur.633...58S}. The dashed lines indicate logarithmic spirals identified through visual inspection.}
    \label{fig:spiral}
\end{figure}

The CO moment-zero map (Fig. \ref{fig:images}) indeed shows indications of spiral-like non-axisymmetric structures. To enhance the visibility of these features, we applied a high-pass filter using expanding Gaussian kernels \citep{2024Natur.633...58S}. After testing various kernel parameters, we found that an expanding kernel with a standard deviation of $50(r/1'')^{0.5}\ {\rm mas}$ yielded the most uniform residual. This residual map was further convolved with a $0\farcs24$ Gaussian to improve the signal-to-noise ratio, resulting in an effective resolution of $0\farcs28$. Figure \ref{fig:spiral} presents the filtered residual map, revealing multiple spiral structures throughout the disc. We visually identified 14 logarithmic spirals extending from $r\simeq0\farcs75$ (88 au) to $3\farcs5$ (410 au), with typical pitch angles of approximately $10^\circ$.
The dominant mode is $m\sim4$, although higher modes could remain undetected because of the limited spatial resolution \citep{2014MNRAS.444.1919D}.

\section{Discussion} \label{sec:disc}

\subsection{Gas and dust masses}
The gas mass within the outer ring ($50 < r < 90$ au) is estimated to be $22$--$90\ M_{\rm Jup}$, which exceeds the mass of the Minimum Mass Solar Nebula \citep[MMSN; e.g.,][]{1981PThPS..70...35H}.
{
Using the dust surface density profiles derived by \citet{2026ApJ..1007..198Y} with the \citet{2010A&A...512A..15R} opacity model, we constrain the dust mass in the same radial range to $0.092$--$0.13\ M_{\rm Jup}$ ($29$--$41\ M_{\oplus}$).
}
These results suggest that the amount of material in the HD 169142 disc is enough for (additional) planet formation, despite the system age of ${\sim}10$ Myr \citep{2007ApJ...665.1391G, 2017ApJ...850...52P}.

Previous pressure-broadening measurements for the TW Hya and J1604 discs \citep{2022ApJ...937L..14Y, 2025ApJ...984L..19Y} have similarly suggested that these discs retain substantial gas masses, even at estimated ages of $3$--$10$ Myr.
Early studies using infrared observations of young clusters estimated disc lifetimes by showing that the fraction of sources with significant infrared excess drops from nearly $100\%$ to $50\%$ by an age of approximately $3$ Myr, approaching zero by $6$ Myr \citep{2001ApJ...553L.153H}.
However, subsequent high-sensitivity infrared surveys found that the disc fraction remains nearly constant at $5$--$20\%$ between $3$ and $10$ Myr \citep{2014A&A...561A..54R, 2015A&A...576A..52R}, indicating that a subset of discs retains non-negligible dust masses beyond $3$ Myr.
While constraining the gaseous component is more challenging, \citet{2010A&A...510A..72F} derived a similar timescale for gas dissipation based on the fraction of accreting stars.
Nevertheless, these findings do not preclude the possibility that a small fraction of discs may retain significant gas reservoirs in the outer region even after $3$ Myr.

In this context, two possible explanations emerge for the detection of the large gas masses. First, the actual lifetime of the outer gas disc can be significantly longer than the classical estimate of $3$ Myr.
In this scenario, infrared excess studies \citep[e.g.,][]{2001ApJ...553L.153H} may not trace the gaseous component.
Even after the infrared excess diminishes, a substantial gas reservoir may persist, a situation that aligns with the radial drift of dust grains.
However, this may create tension with the low detection rates of accreting stars \citep{2010A&A...510A..72F}, which primarily trace gas in the inner regions.
In such a case, dissipation mechanisms such as photoevaporation rather than stellar accretion should be considered, since this would make survival of the outer disc possible. Furthermore, this scenario is consistent with the exceptionally low turbulence levels suggested in some discs \citep[e.g.,][]{2022ApJ...930...11V}.

Second, the gas disc lifetime can be generally comparable to the dust disc lifetime, but discs can persist beyond $3$ Myr under exceptional physical conditions. This would correspond to the nearly constant dust disc fractions observed after $3$ Myr.
Such cases might involve slow gas dissipation due to low photoevaporation rates \citep{2020MNRAS.496L.111C, 2021ApJ...915...90N, 2023ApJ...959L..28N} or a supplemental mass supply via late-stage infall \citep{2024ApJ...972L...9W}.

To draw definitive conclusions, however, further observations of more discs are required given that the current sample is limited and biased.

\subsection{Gas and dust radial profiles}
{ 
The peak gas and dust surface densities in the outer ring are $13$--$51\ {\rm g\ cm^{-2}}$ and $0.19$--$0.37\ {\rm g\ cm^{-2}}$} \citep{2026ApJ..1007..198Y}, respectively. These values significantly exceed the radially extrapolated minimum mass solar nebula (MMSN) values of $3.3$ and $0.06\ {\rm g\ cm^{-2}}$ \citep{1981PThPS..70...35H}. Consequently, the disc contains a sufficient reservoir of gas and dust for planet formation, not only in terms of total mass but also in terms of local surface density.

The peak location of the dust surface density at $r{\sim}65$ au coincides with the gas pressure maximum (Figure \ref{fig:sigmas}). This spatial correlation suggests that dust grains are trapped within the pressure trap, potentially accelerating planetesimal formation \citep[e.g.,][]{1972fpp..conf..211W}. Similar correspondences between dust ring locations and local pressure maxima have been observed via pressure-broadening analysis \citep{2025ApJ...984L..19Y} and from kinematic deviations \citep{2020MNRAS.495..173R, 2023A&A...674A.113I, 2025ApJ...984L..11S}.
Notably, the HD 169142 disc exhibits multiple dust rings between $50$ and $90$ au. These rings might correspond to multiple gas pressure maxima that remain unresolved at our current spatial resolution.
Further details are discussed in Section \ref{sec:g2d}.

The outer extent of our derived gas surface density profile may be limited by CO freeze-out near the midplane, as temperatures reach ${\sim}20$ K between $100$ and $150$ au \citep[Fig. \ref{fig:gas_posterior};][]{2023A&A...678A.146B}. Additionally, the CO gas disc extends up to $3''$ (${\sim}350$ au), indicating that the outer disc regions still harbor a substantial gas mass.

\subsection{Gas-to-dust ratio} \label{sec:g2d}
Dust trapping at gas pressure maxima can lead to significant enrichment of the dust surface density \citep[e.g.,][]{2008A&A...487L...1B}.
{
However, using the dust surface density profile from \citet{2026ApJ..1007..198Y}, we estimate a gas-to-dust surface density ratio of $35$--$270$ at the ring peak.
}
This indicates only moderate enrichment, falling short of the typical threshold for the streaming instability \citep[${\sim}10$;][]{2005ApJ...620..459Y}. We note, however, that dust surface densities carry large uncertainties due to poorly constrained opacity models. Adopting the DSHARP opacity model \citep{2018ApJ...869L..45B} would decrease the gas-to-dust ratios by a factor of six, resulting in a relatively dust-rich environment, although \citet{2026ApJ..1007..198Y} found that the \citet{2010A&A...512A..15R} model provides a better fit to the HD 169142 data.

Several factors may explain the relatively high gas-to-dust ratio.
First, if the ratio of turbulence to dust coupling ($\alpha/{\rm St}$) is sufficiently large, grains remain well-coupled to the gas, limiting their accumulation. However, the presence of narrow, spatially resolved rings at $60$ au \citep{2019AJ....158...15P} suggests that this coupling is not the primary cause. Second, the dust trap might be ``leaky,'' allowing small grains to be advected \citep{2023A&A...670L...5S}. Third, dust grains may have already been incorporated into planetesimals or protoplanets. \citet{2019AJ....158...15P} proposed that the triple-ring structure at $60$ au could be explained by a $10\ M_\oplus$ mini-Neptune formed approximately $0.05$ Myr ago. If such a planet formed via core accretion, a significant population of planetesimals, undetected at millimeter wavelengths, must exist.
Finally, this ratio can also be naturally explained by recent infall of material from the ISM, given that such material has a ratio of ${\simeq}100$.

\subsection{Protoplanet HD 169142 b} 
\citet{2023MNRAS.522L..51H} identified the protoplanet HD 169142 b at $r{\sim}37$ au, in between the first and second major dust rings, with VLT/SPHERE.
This radius aligns remarkably well with the observed gap in the gas surface density. If this gap is carved by the planet, its mass can be estimated from the gap depth. We estimate a gas surface density gap depth of approximately $1/6$ by extrapolating the radial profile from the outer region. Following the relations in \citet{2015ApJ...806L..15K}, the planet mass is estimated to be $0.1$--$3\ M_{\rm Jup}$ for turbulence values of $\alpha=10^{-4}$--$10^{-2}$, where the gas scale height is derived from our temperature posterior. While the actual gap might be deeper than $1/6$ due to limited constraints at $40$ au, the peak brightness temperature of ${\rm C^{18}O}\ J{=}2{-}1$ drops by only a factor of two between $60$ au and $40$ au, suggesting the density depletion is not extreme. For comparison, a gap depth of $1/100$ would imply a mass of $0.4$--$13\ M_{\rm Jup}$. The inferred mass is comparable to that of the confirmed protoplanets in the PDS 70 system \citep{2018A&A...617A..44K, 2025A&A...698A..19T} and the WISPIT 2 system \citep{2025ApJ...990L...8V}.

\subsection{Potential gravitational instability} \label{sec:gi_discussion}
The relatively high gas surface density suggests that Toomre's $Q$ parameter is on the order of unity.
In this regime, the disc is marginally gravitationally unstable and typically exhibits multiple tightly wound spiral arms \citep{2016ARA&A..54..271K}. The detection of an $m\gtrsim4$ mode in the CO-integrated intensity map suggests the presence of such an instability.

Nevertheless, several mechanisms other than GI can drive spiral structures in a disc. Planet-disc interactions are among the most prominent of these; however, such interactions typically produce prominent $m=1$--$2$ spirals. Furthermore, the pitch angles of these spirals tend to increase with distance from the planet \citep[e.g.,][]{2018ApJ...862..103D, 2023ASPC..534..423B}.
Thus, it is unlikely that the observed spirals are driven by the proposed HD 169142 b. 
\citet{2025ApJ...984L..21B} also presented simulations of other potential mechanisms, such as vertical shear instability and magneto-rotational instability. However, these instabilities primarily manifest as spiral features in kinematic deviations from the Keplerian velocity and cannot readily account for the density or temperature spirals traced by the CO-integrated intensity map.
Another possible mechanism is the Rossby wave instability \citep{1999ApJ...513..805L, 2015ApJ...805...15B}; however, this requires steep surface density perturbations around the gas pressure maxima \citep{2016ApJ...823...84O}, and the condition is likely not satisfied in this disc.
Therefore, GI without fragmentation remains one of the most likely explanations for the observed spirals, while we do not formally exclude other possibilities.

Nonetheless, numerical simulations suggest that such a gravitationally unstable state can persist for only ${\sim}10^4$ years without an additional mass supply \citep{2019ApJ...871..228H}.
Given the age of the HD 169142 disc (${\sim}10$~Myr) and the absence of a circumstellar envelope \citep{2007ApJ...665.1391G, 2017ApJ...850...52P}, continuous mass loading from an envelope, as seen in deeply embedded protostars, is improbable.

A potential solution to this discrepancy lies in the recently proposed late infall scenario \citep{2024A&A...691A.169W, 2024ApJ...972L...9W, 2025NatAs...9..862P}. In this scenario, interstellar medium (ISM) infall onto protoplanetary discs occurs over a timescale of several Myr via Bondi-Hoyle-Lyttleton (BHL) accretion, which could sustain a large disc mass. The current total disc mass can be roughly estimated as $M_\star / 4 \sim 0.4\ M_\odot$, based on the empirical relation where the disc-to-star mass ratio is approximately the inverse of the dominant azimuthal mode of the spiral arms \citep{2015ApJ...812L..32D}, although we note that this mass is an upper limit.
If this disc mass was accumulated within the last 5~Myr, the mass accretion rate from the ISM would be ${\sim}10^{-7}\ {M_\odot\ {\rm yr^{-1}}}$, which is achievable through BHL accretion \citep{2024ApJ...972L...9W}. 
A relevant example of this scenario was recently reported by \citet{2025ApJ...981L..30S}, who found evidence of infalling gas triggering GI in the AB Aur disc. However, the AB Aur disc differs from the HD 169142 disc in several respects. First, the instability in AB Aur is significantly more violent than in HD 169142, characterized by dominant low-$m$ spirals and potential fragments \citep{2022NatAs...6..751C}. Second, infrared observations of AB Aur reveal multiple prominent spiral features, whereas only one faint spiral is detected in HD 169142 \citep{2017ApJ...850...52P, 2023MNRAS.522L..51H}. Finally, while AB Aur is located at the edge of the Taurus-Auriga molecular cloud, HD 169142 is isolated from any major molecular clouds. Thus, even if late infall has played a role in the HD 169142 disc, it likely occurred in the past, and the disc may currently be in a relatively quiescent phase, potentially similar to the isolated but unstable disc around IM Lup \citep{2025NatAs...9.1672Y}.

In this context, the spiral structure can also be induced by the late infall itself if it is ongoing \citep{2026A&A...708A..93H}, instead of GI and other mechanisms.
A more detailed study of these spiral structures is needed to determine their origin.

\subsection{CO/H$_2$ ratio}
The ${\rm CO/H_2}$ ratio is constrained to $10^{-4}$--$10^{-3}$ assuming dynamical stability.
Furthermore, if $Q \approx 1$, as suggested by the spiral detection, a ${\rm CO/H_2}$ ratio of ${\sim}10^{-4}$ is preferred. This is consistent with previous estimates based on the low ${\rm N_2H^{+}/C^{18}O}$ ratio \citep{2023A&A...678A.146B}. This ratio aligns with the nominal value in the ISM and is higher than the ratios typically inferred for T Tauri discs \citep[e.g., ][]{2022ApJ...937L..14Y, 2021ApJS..257....5Z}.
This suggests that CO depletion in the HD 169142 disc is limited, likely due to the high luminosity of the central Herbig Ae star.
This dichotomy in CO depletion between Herbig stars and T Tauri stars is also supported by larger samples \citep{2025ApJ...984L..18T}.

\section{Summary} \label{sec:conc}

In this study, we detected pressure-broadened line wings in \ico observations of the HD 169142 disc. This detection was made possible by the high sensitivity achieved through combining multiple archival observing programs. Our constraints on the total gas surface density, including the molecular hydrogen component, provide a robust foundation for discussing the processes of planet formation within the disc. Furthermore, we found evidence of marginal gravitational instability extending across the disc. Our main findings are summarized as follows:

\begin{itemize}
    \item We detected significantly broadened line wings in the \ico spectra of the HD 169142 disc, which are well explained by the pressure-broadening effect. This marks the third detection of pressure broadening in a protoplanetary disc, following TW Hya \citep{2022ApJ...937L..14Y} and RX J1604.3-2130 A \citep{2025ApJ...984L..19Y}. We also ruled out the possibility that these wings are observational artifacts through synthetic observations (Appendix \ref{app:sim}).
    
    \item Analysis of these line wings allowed us to constrain the gas surface density profile between $r=40$ and $90$ au. The profile exhibits a prominent peak at $r{\sim}60$ au, confirming the presence of a substantial gas ring structure.
    
    \item For a broad range of the CO/H$_2$ ratio, $10^{-7}$--$10^{-3}$, the peak gas surface density at $r{\sim}60$ au is constrained to $10$--$1000\ {\rm g\ cm^{-2}}$. 
    { By combining the dynamical stability constraint with the upper limit on the CO abundance, we narrowed this range to $13$--$51\ {\rm g\ cm^{-2}}$. }
    Integrating this profile yields a total gas mass for the ring of $22$--$90\ {M_{\rm Jup}}$. These results demonstrate that additional planet formation is quantitatively feasible in this disc despite its age of ${\sim}10$ Myr. The resultant gas mass is also consistent with recent ${\rm ^{13}C^{18}O}$ observations \citep{2026AJ....171..128B}.
    
    \item The depletion of gas surface density interior to the gas ring supports the presence of the protoplanet HD 169142 b. Based on the depth of this gas gap, we estimate the planet's mass to be $0.1$--$3\ {\rm M_{\rm Jup}}$.
    
    \item We found that the peak radius of the dust surface density coincides with the local midplane gas pressure maximum. This alignment supports the scenario of dust ring formation via trapping at pressure maxima. { However, the estimated gas-to-dust ratio of $35$--$270$ at the dust ring peak suggests only moderate enrichment, despite considerable uncertainties.} This may be explained by the recent formation of a protoplanet within the ring, as suggested by the presence of multiple narrow dust rings within the single broader gas ring \citep{2019AJ....158...15P}.
    
    \item The constrained gas mass suggests that Toomre's $Q$ is of the order of unity, indicating a marginally gravitationally unstable state. On the \ico integrated intensity map, we identified multiple tightly wound spirals across the disc. These spirals could be induced by marginal gravitational instability. However, this scenario would require a recent supply of mass, potentially via late-stage infall from the interstellar medium.
    
    \item A CO/H$_2$ ratio of ${\sim}10^{-4}$ provides the most consistent explanation for all observational data. This ratio aligns with the limited CO depletion expected for luminous Herbig Ae stars, contrasting with the severe depletion often observed in T Tauri systems.
\end{itemize}

\begin{acknowledgements}
      { We thank the referee for the constructive comments and suggestions that helped improve the manuscript. }
      This paper makes use of the following ALMA data: ADS/JAO.ALMA \#2013.1.00592.S, 2015.1.00490.S, 2015.1.01301.S, and 2016.1.00344.S. ALMA is a partnership of ESO (representing its member states), NSF (USA), and NINS (Japan), together with NRC (Canada), NSTC and ASIAA (Taiwan), and KASI (Republic of Korea), in cooperation with the Republic of Chile. The Joint ALMA Observatory is operated by ESO, AUI/NRAO, and NAOJ.
      T.C.Y. and G.R. acknowledge support from the European Union (ERC Starting Grant DiscEvol, project number 101039651) and from Fondazione Cariplo, grant No. 2022-1217. { SF acknowledges funding from the European Union (ERC, UNVEIL, 101076613). } 
      MB-A acknowledges funding from the European Union's Horizon Europe research and innovation programme under the Marie Skłodowska-Curie grant agreement No. 101281707 (InnerDisk).
      Views and opinions expressed are, however, those of the author(s) only and do not necessarily reflect those of the European Union the European Research Executive Agency, or the European Research Council. Neither the European Union nor the granting authority can be held responsible for them.
      Support for AFI was provided by NASA through the NASA Hubble Fellowship grant No. HST-HF2-51532.001-A awarded by the Space Telescope Science Institute, which is operated by the Association of Universities for Research in Astronomy, Inc., for NASA, under contract NAS5-26555. 
      This work was supported by Grant-in-Aid for JSPS Fellows, JP23KJ1008 (T.C.Y.). 
      { We used ChatGPT (OpenAI) to assist with language editing and improve the clarity of the manuscript. }
\end{acknowledgements}

\bibliographystyle{aa}
\bibliography{reference_ads, others}

\begin{appendix}

\onecolumn
\nolinenumbers

\section{A New Weighting Scheme} \label{app:weighting}

\subsection{Background}
In the CLEAN algorithm for interferometric imaging, the point spread function (PSF), or ``dirty beam'', is determined by the inverse Fourier transform of the gridded and weighted visibility sampling function. Consequently, for a given uv-plane, the weighting scheme controls the shape of the PSF. For a single observing program, the PSF shape is typically optimized to resemble a Gaussian by selecting an appropriate combination of antenna configurations under the routinely used Briggs weighting scheme \citep{1995PhDT.......238B}. However, when multiple observing programs are combined, as in this study, the PSF can significantly deviate from a Gaussian beam.

Deviations from a Gaussian PSF can cause a mismatch between the actual PSF and the CLEAN beam.
Since the CLEAN algorithm must be stopped at a certain threshold, the flux in the area which is not covered by the CLEAN beam may remain in the CLEAN image. This results in significant spatially correlated noise \citep[e.g.,][]{2022SPIE12190E..1CT}, which could produce artifacts. For point source flux estimates, this issue can be partially corrected using the method proposed by \citet{1995AJ....110.2037J}. In this approach, the residual image is multiplied by the ratio of the CLEAN beam volume to the PSF beam volume before adding it to the convolved CLEAN models. However, this approach does not address unCLEANed flux distributed across the image. Furthermore, the PSF volume is mathematically ill-defined, and the results can vary significantly depending on the method used to estimate the PSF volume \citep[by an order of magnitude in signal-to-noise ratio;][]{2022MNRAS.513.5790C}. Note that alternative imaging algorithms, such as regularized maximum likelihood (RML) methods \citep[e.g.,][]{2023PASP..135f4503Z, 2020ascl.soft06002N}, may bypass this problem.

The Briggs weighting scheme defines the weight of a uv cell $(p, q)$ as:
\begin{equation}
    W_{\rm pq} = \frac{1}{S^2 + 2\sigma_{pq}^2},
\end{equation}
where $S$ is a function of the robust parameter, and $\sigma_{pq}^2$ is the thermal noise of the uv cell \citep{1995PhDT.......238B}. If $S \gg \sigma_{pq}$, the weighting converges to uniform weighting. Conversely, if $S \ll \sigma_{pq}$, the weighting converges to natural weighting. This scheme is a mathematical solution to an optimization problem that minimizes the $L_2$ norm of a noise-corrupted dirty beam.

\subsection{Proposed Weighting Scheme}
The critical limitation of the Briggs weighting scheme is that it relies solely on information from individual uv cells. In other words, a uv cell does not account for the density of uv cells across the entire uv-plane. Consequently, for observations with a large dynamic range in spatial frequency and multiple antenna configurations, the density of effective uv cells at small uv distances tends to be much higher than at large uv distances. Uniform weighting does not perfectly address this imbalance because it assigns uniform weights to data points within a single uv cell. This leads to unbalanced weighting across the uv-plane. This ultimately results in broad shoulders in the PSF, especially if an additional uv-taper is necessary for imaging.

To maintain a uniform effective density of uv cells across the uv-plane, we propose a new grid-less density weighting scheme. The weight for the $i$-th uv point is defined as:
\begin{equation} \label{eq:wi}
    w_i = \frac{d_N^2}{\sigma_i^2},
\end{equation}
where $d_N$ is the uv distance to the $N$-th closest point measured from the $i$-th uv point, and $\sigma_i$ is the thermal noise of the $i$-th uv point. In sparse regions of the uv-plane, $d_N$ tends to be large, resulting in relatively high weights. Conversely, in dense regions, weights become smaller. This density estimate considers multiple neighboring uv cells (here we employ uv-grids to estimate the density although the scheme itself is essentially grid-less), achieving more uniform weighting across the uv-plane. The parameter $N$ is free and should be determined based on the actual data distribution.

This weighting scheme is conceptually similar to superuniform weighting \citep{1995PhDT.......238B}, which is essentially uniform weighting that uses multiple neighboring uv cells for density estimation. However, our method adaptively scales the density estimation area depending on the location in the uv-plane, providing a better balance across the uv-plane. Additionally, density is estimated by measuring the area containing a fixed number of data points $N$, rather than counting data points within a fixed area. This approach may suppress catastrophic gridding errors \citep{1995PhDT.......238B}, as the density estimate always depends on $N$ data points.

This scheme is essentially gridless. Gridless weighting itself was proposed by \citet{1995PhDT.......238B}. However, it was computationally infeasible at the time due to high computational costs. Measuring distances between $M$ cells requires $\mathcal{O}(M^2)$ operations. With ALMA data containing $M \sim 10^7$ data points, this remains an issue. Therefore, in practice, we pre-grid the uv points and calculate $d_N$, as the optimal $N$ is typically larger than the number of points in the densest uv cell. In addition, since this weighting scheme is close to uniform weighting, the PSF tends to be sharp, and surface brightness sensitivity may be reduced. To mitigate this, we apply uv-tapering to the weighted data during imaging.

\subsection{Demonstration}

\begin{figure*}[hbtp]
\centering
    \includegraphics[width=1.0\textwidth]{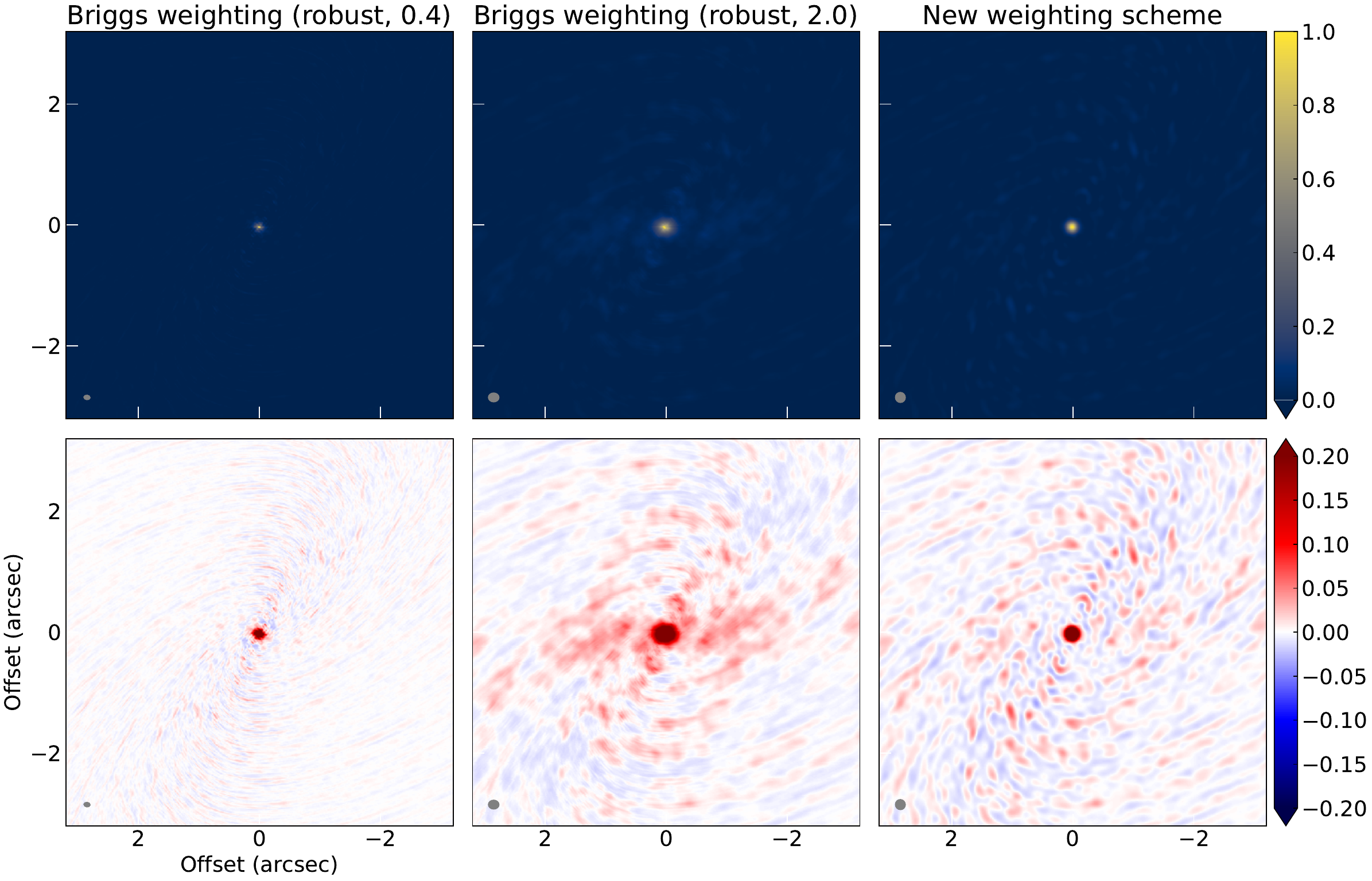}
    \caption{Point spread functions (PSFs) for different weighting schemes: Briggs weighting with robust parameters of 0.4 and 2.0, and the proposed weighting scheme. The upper and lower rows show the same PSFs with different color ranges. The ellipse at the bottom left corner indicates the CLEAN beam determined by the CASA {\tt tclean} task.}
    \label{fig:weighting1}
\end{figure*}

\begin{figure*}[hbtp]
\centering
    \includegraphics[width=1.0\textwidth]{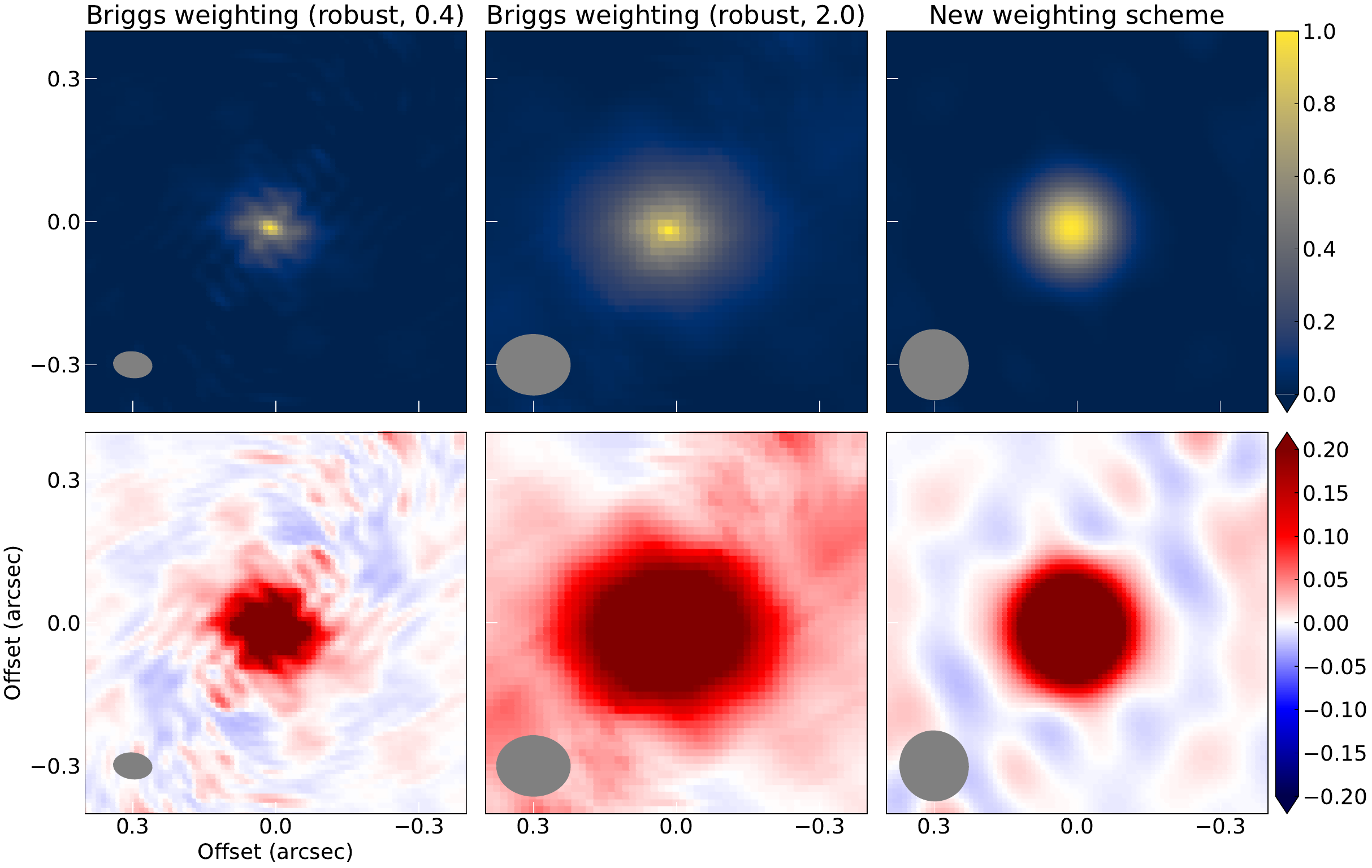}
    \caption{Zoomed-in version of Figure \ref{fig:weighting1}.}
    \label{fig:weighting2}
\end{figure*}

We demonstrate the new weighting scheme using the \ico data. First, we generated PSFs for Briggs weighting with robust parameters of 0.4 and 2.0 using CASA \citep{2022PASP..134k4501C}. In the case of robust $=0.4$, the beam size is estimated to be ${\sim}70$ mas, but a broad shoulder emerges outside the beam, despite the suppression of sidelobes (Figures \ref{fig:weighting1} and \ref{fig:weighting2}). Additionally, the beam size is too small to achieve sufficient surface brightness sensitivity. For robust$=2.0$, the beam size increases to ${\sim}150$ mas, significantly improving surface brightness sensitivity. However, the beam shape becomes quite distorted, with prominent sidelobes and an extended shoulder of the main lobe exceeding two CLEAN beams (Figures \ref{fig:weighting1} and \ref{fig:weighting2}).

We applied the new weighting scheme to the same visibility data. First, we counted the number of visibility points in each gridded uv cell. The grid size was determined by the field of view to mimic the CASA {\tt tclean} task. Then, we set $N$ as 40 times the maximum number of visibility points in a single cell. This value was determined by testing several $N$ values to find a balance between sensitivity and beam shape. The weight of each point was calculated using Equation (\ref{eq:wi}). The weighted visibility data were then imaged using the {\tt tclean} task with natural weighting to directly adopt the manually assigned weights and a Gaussian uv taper of $0\farcs14$.

With the new weighting scheme, the PSF is significantly improved compared to Briggs weighting. Specifically, the main lobe closely resembles a Gaussian. In terms of point source sensitivity, the channel maps have noise levels of 1.5, 1.3, and 1.6 ${\rm mJy\ beam^{-1}}$ for robust$=0.4$, robust$=2.0$, and the new weighting scheme, respectively. Thus, the new weighting achieves a much better PSF without a significant reduction in sensitivity. We decided to apply this new weighting scheme to the CO data discussed in this study.

\section{Synthetic Observations} \label{app:sim}

In general, images obtained through radio interferometric observations are affected by finite dynamic ranges in both the spatial and spectral domains. Therefore, the detected \ico line wings might be explained by imaging or instrumental artifacts. To test this possibility, we performed synthetic observations.

We constructed model image cubes to mimic the observed emission with and without accounting for the pressure-broadened line wings. For the model image without pressure broadening, we assumed that the \ico spectrum at each position in disc polar coordinates $(r_d, \theta_d)$ can be expressed as:
\begin{eqnarray}
    I_{\rm sim}(v) &=& I_0(1 - e^{-\tau_{\rm sim}(v)}), \\
    \tau_{\rm sim}(v) &=& \exp\left ( -\frac{(v-v_{\rm 0})^2}{2\Delta v^2} \right ), \label{eq:gaussiantau} \\
    v_0 &=& v_{\rm sys} + \sqrt{ \frac{G M_\star}{r_d} } \cos(\theta_d) \sin(i),
\end{eqnarray}
where the systemic velocity $v_{\rm sys} = 6.9\ {\rm km\ s^{-1}}$, stellar mass $M_\star = 1.47\ {M_\odot}$, and inclination angle $i=13^\circ$ are adopted. $G$ is the gravitational constant. $I_0$ and $\Delta v$ represent the peak intensity and line width, respectively, and are defined as:
\begin{eqnarray}
    I_{0} &=& 70 \left( \frac{r_d}{1''} \right)^{-0.8}\ {\rm mJy\ beam^{-1}}, \\
    \Delta v &=& 0.2\left( \frac{r_d}{1''} \right)^{-0.5}\ {\rm km\ s^{-1}},
\end{eqnarray}
within a radial range of $0\farcs1 < r_d < 3\farcs3$. For the image cube with pressure broadening, we use the peak-normalized Voigt function with a Gaussian width of $\Delta v$ and a Lorentzian width of $0.25 \times \Delta v$ at $0\farcs4<r<0\farcs8$ and zero at other radii, instead of the Gaussian in Eq. \ref{eq:gaussiantau}. These quantities were determined by visual inspection of the observed image cubes as well as the stacked spectra (Figures \ref{fig:teardrop} and \ref{fig:slice}). The purpose of these models is not to construct a high-fidelity representation or to provide a physical interpretation, but rather to check for potential artifacts. The model image cubes were projected onto the plane of the sky using an inclination angle of $i=13^\circ$, a position angle of $5^\circ$, and a distance to the system of 117 pc.
\begin{figure}[hbtp]
    \includegraphics[width=1.0\textwidth]{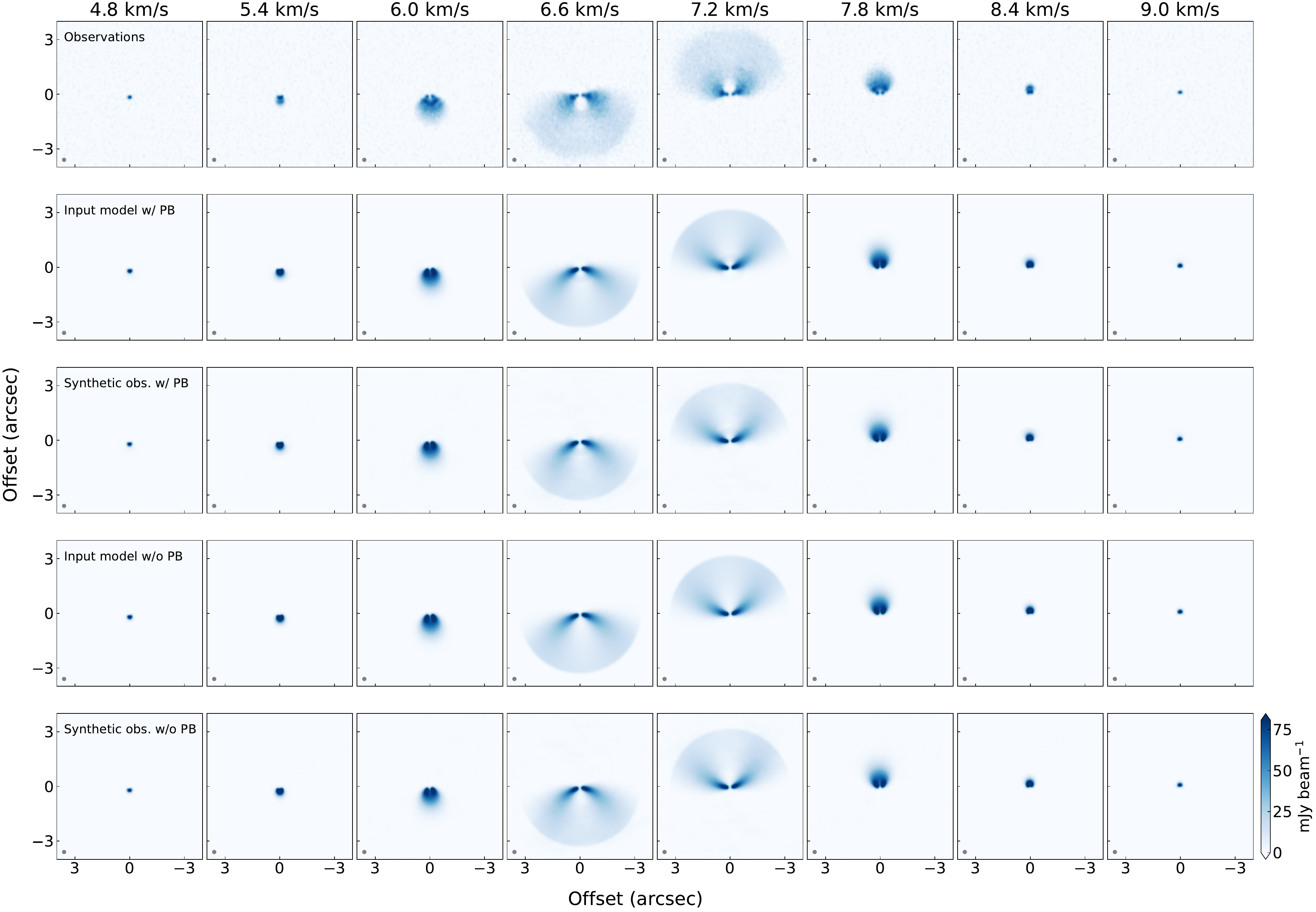}
    \caption{\ico channel maps of the observations (first row), input model for the synthetic observations (second row), and CLEAN product of the synthetic observations (third row), for the case with pressure-broadening. The last two rows are the same as the second and third rows, but for the case without pressure-broadening. All images have a beam size of $0\farcs15$ for a fair comparison, as indicated by the gray circle at the bottom left. The image cubes for both actual and synthetic observations were originally created with a 0.2 $\rm km\ s^{-1}$ channel width. However, only one out of every three channels is plotted. The synthetic models both with and without pressure-broadening reproduce the sky brightness distribution well.}
    \label{fig:app_sim1}
\end{figure}
In Figure \ref{fig:app_sim1}, we compare the channel maps of the observations and the constructed models smoothed by a $0\farcs15$ beam. The model successfully reproduces the intensity distribution of the observations.

We generated synthetic visibilities using these model image cubes. First, we created the image cube with a $0.016\ {\rm km\ s^{-1}}$ channel width. Then, using the Python module ${\tt galario}$ \citep{2018MNRAS.476.4527T}, the channel maps were Fourier transformed and sampled at the same uv points as the observations. The visibility cubes were further convolved with a spectral response function along the velocity axis. The spectral response function is defined as:
\begin{equation}
    w_{s}(v) = {\rm FT}(w_{H}(t))\ast w_{R} (v), 
\end{equation}
where ${\rm FT}$ denotes the Fourier transform from the time domain to the frequency (velocity) domain, $w_{H}(t)$ is the Hanning function, $\ast$ means convolution, and $w_{R}(v)$ is the rectangular function. The Fourier-transformed Hanning function represents the intrinsic spectral response, while the rectangular function mimics the effect of online channel averaging \citep{cortes_2025_14933753}\footnote{See also \url{https://safe.nrao.edu/wiki/pub/Main/ALMAWindowFunctions/Note_on_Spectral_Response.pdf}}.

The observations analyzed in this study consist of several different spectral setups. Therefore, we conservatively adopted the spectral response of the dataset with the coarsest velocity resolution (\# 2016.1.00344.S) for all visibility data. This dataset has a channel width of 117 kHz with a channel averaging factor of 4. To mimic this, we set the full width at half maximum (FWHM) of ${\rm FT}(w_{H}(t))$ to $0.04\ {\rm km\ s^{-1}}$, corresponding to $117/4 \simeq 30\ {\rm kHz}$. Additionally, we aimed to generate CASA measurement sets with a channel width of $0.18\ {\rm km\ s^{-1}}$ for imaging with a channel width of $0.2\ {\rm km\ s^{-1}}$. Thus, we set the FWHM of $w_{R}(v)$ to $0.18\ {\rm km\ s^{-1}}$.
\begin{figure}[hbtp]
\centering
    \includegraphics[width=0.5\textwidth]{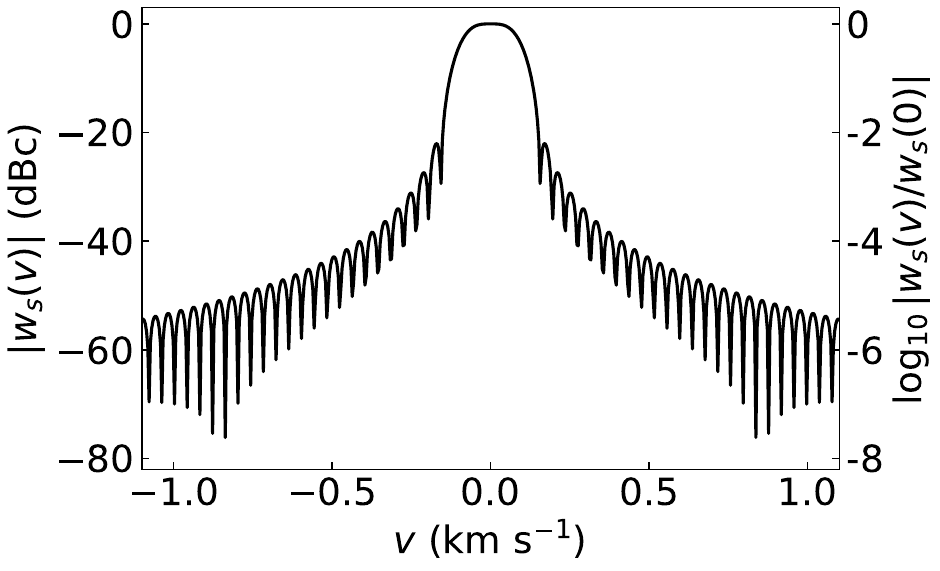}
    \caption{Spectral response function $w_{s}(v)$ assumed in the synthetic observations. Note that the absolute value is plotted, but $w_{s}(v)$ itself can take negative values. The definition of dBc is $10 \log_{10} |w_{s}(v)/w_{s}(0)|$.}
    \label{fig:spectres}
\end{figure}

The resultant spectral response function is shown in Figure \ref{fig:spectres}. After convolving the visibility spectra with this spectral response function, we interpolated them to match the velocity channels of the actual observations. The interpolated visibilities were saved as CASA measurement sets. Note that we did not add thermal noise, as the focus is on systematic errors due to instrumental or imaging artifacts. However, we assumed the same visibility weighting as in the observations, as discussed in Appendix \ref{app:weighting}.

The measurement sets were then CLEANed using the CASA task ${\tt tclean}$. The imaging parameters were identical to those used for the actual observations. We adopted a CLEAN threshold of $4.8\ {\rm mJy\ beam^{-1}}$, corresponding to $3\sigma$ in the observations, and applied the same CLEAN mask as for the actual observations. The resultant channel maps are shown in Figure \ref{fig:app_sim1}. The synthetic observations successfully reproduce the input model in both cases, with and without pressure broadening.
\begin{figure}[hbtp]
\centering
    \includegraphics[width=1.0\textwidth]{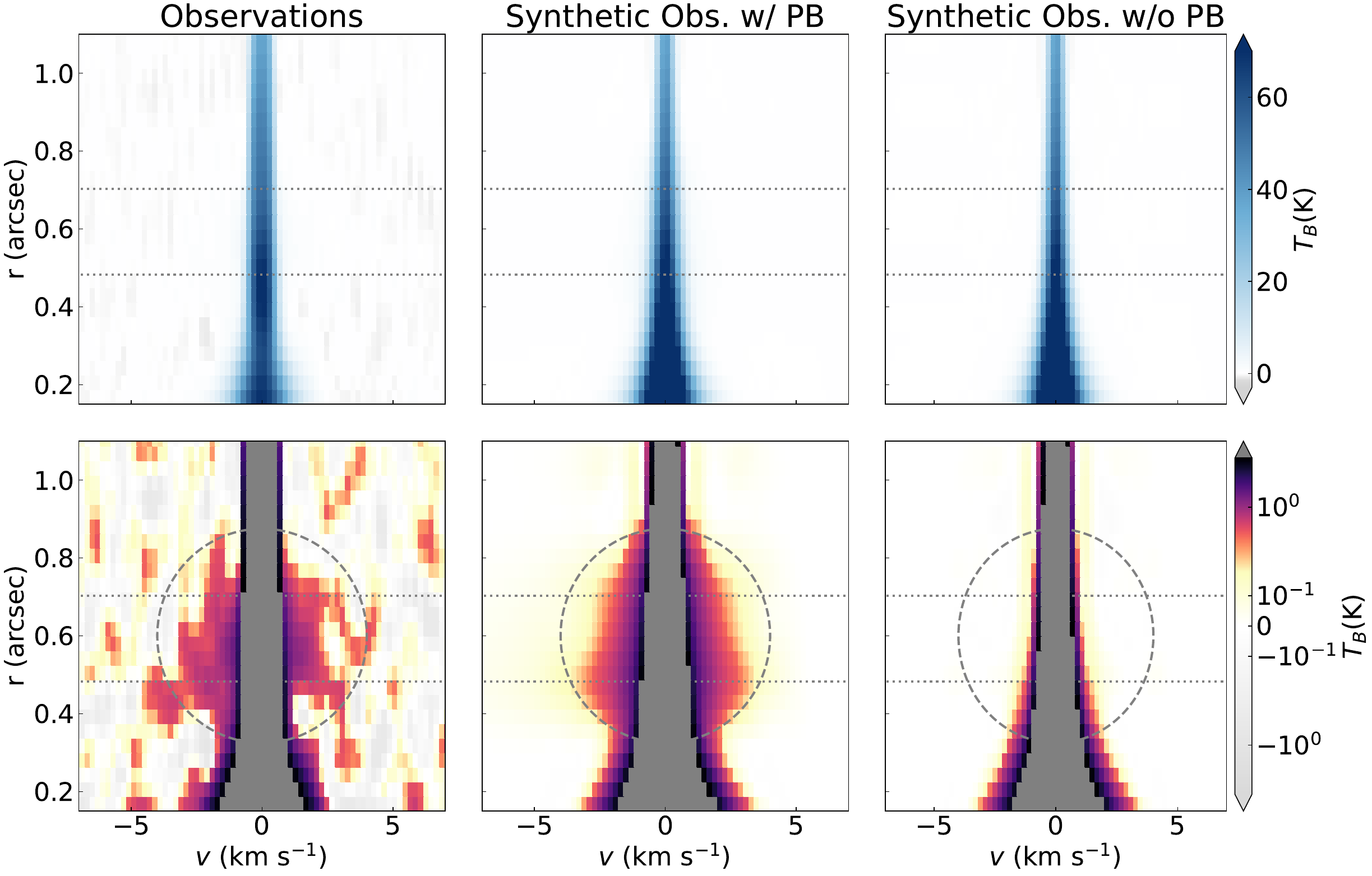}
    \caption{Azimuthally stacked spectra of actual observations (left), synthetic observations with pressure-broadening (PB, middle), and synthetic observations without pressure-broadening (right) with two different color scales (see also Figure \ref{fig:teardrop}).}
    \label{fig:teardrop_sim}
\end{figure}

However, imaging artifacts due to sidelobes could remain if the CLEAN algorithm cannot fully remove them. By following the method described in Section \ref{sec:stacked}, we created azimuthally stacked spectra of the synthetic observations. In Figure \ref{fig:teardrop_sim}, the stacked spectra of the actual and synthetic observations are compared. It is evident that the synthetic observations with pressure broadening show significant line wings similar to the actual observations. If pressure broadening is not taken into account, the line wings do not emerge. This indicates that the detected line wings are real signals; they are likely due to broad line wings rather than artifacts caused by the spectral response or imaging process.
\end{appendix}

\end{document}